\documentclass[sigconf,nonacm]{acmart}
\usepackage{amsmath}
\usepackage{enumitem}
\usepackage{tikz}
\usetikzlibrary{arrows.meta,positioning}
\hypersetup{hidelinks}
\newcommand{\system}{LoWiLay}

\begin{document}
\title{LoWiLay: A Software-Only PHY Overlay for Wi-Fi Range Extension}

\author{Anatolij Zubow}
\email{zubow@tkn.tu-berlin.de}
\affiliation{%
  \department{Telecommunication Networks Group}
  \institution{Technische Universit{\"a}t Berlin}
  \city{Berlin}
  \country{Germany}
}

\author{Sascha Rösler}
\email{roesler@tkn.tu-berlin.de}
\affiliation{%
  \department{Telecommunication Networks Group}
  \institution{Technische Universit{\"a}t Berlin}
  \city{Berlin}
  \country{Germany}
}

\author{Falko Dressler}
\email{dressler@tkn.tu-berlin.de}
\affiliation{%
  \department{Telecommunication Networks Group}
  \institution{Technische Universit{\"a}t Berlin}
  \city{Berlin}
  \country{Germany}
}

\begin{abstract}
Wi-Fi-based Internet of Things deployments often send short sensor readings, alarms, or control messages, yet attenuation from distance or obstacles can disrupt their links.
A low-rate fallback could preserve connectivity using the commodity Wi-Fi radios already installed at both endpoints.
We propose \system{}, a software physical-layer overlay that emulates LoRa-like chirps through 802.11b complementary code keying transmissions and uses Wi-Fi spectral scanning together with a convolutional neural network (CNN) for decoding.
The CNN is trained on observations of the emulated waveforms, including Wi-Fi header distortions.
Reed--Solomon coding corrects symbol errors, while a joint search for packet start and carrier frequency offset (CFO) aligns the spectral powers.
Cyclic redundancy checks help select the packet start and frequency alignment that yield a valid application message.

Waveform-level simulations with four-byte application payloads and gap-free spectral scanning show that three selected \system{} profiles with spreading factors (SFs) 8--10 tolerate 11--17.5~dB more attenuation than 802.11b direct-sequence spread spectrum (DSSS) at 1~Mbps in AWGN and 5--15~dB more in static 802.11ax multipath models B, D, and E at 95\% packet delivery ratio (PDR).
Their RF airtime per message is 13.44--182.24~ms versus 0.48~ms for DSSS.
In separate AWGN tests with the SF10 reference profile (1.625~MHz, 16 chirp classes), CFO search raises PDR from 68.9\% to 98.0\% at $-121.85$~kHz CFO and $-114.5$~dBm.
With that profile, increasing the scan interval from 12.8 to 76.8~$\mu$s raises the sampled SNR threshold for 95\% PDR by 8.5~dB.
A Sionna RT outdoor projection estimates 27.2--49.7\% more area than DSSS at 75\% PDR.
\end{abstract}
\maketitle
\hypersetup{pdfsubject={Preprint}}

\section{Introduction}\label{sec:intro}
IEEE 802.11 (Wi-Fi) links can fail behind obstacles or at the edge of coverage even when an application needs to exchange only a small sensor reading, an alarm, or a short control message.
Such Internet of Things (IoT) applications would benefit from a fallback that trades data rate for additional attenuation tolerance and extended coverage while reusing the Wi-Fi radios installed at both endpoints.
Dedicated LoRa links demonstrate this rate–range tradeoff in the 2.4~GHz band~\cite{janssen2020lora}, but adding such a link between existing Wi-Fi nodes requires additional LoRa radio hardware.

Cross-technology communication (CTC) enables direct links between otherwise incompatible radio technologies. 
One approach is to emulate one technology's waveform with another technology's transmitter~\cite{li2017webee}.
In ResCTC~\cite{zubow2024resctc}, we proposed emulating LoRa waveforms to extend Wi-Fi range and analyzed how the resulting links could improve network resilience by providing more paths between nodes.
The assumption was that transmission and reception could be carried out using unmodified Wi-Fi hardware.
That work left open how to design a link in which one Wi-Fi radio emulates the waveform and another decodes it.

\system{} addresses this gap with a software overlay at the PHY layer that uses Wi-Fi radios at both endpoints.
The sender chooses the payload bits of IEEE 802.11b complementary code keying (CCK) frames so that the transmitted signal approximates LoRa-like chirps.
The receiving Wi-Fi radio supplies spectral-scan power reports, from which a software decoder recovers the application message.

The design builds on Wi-Lo++ waveform emulation~\cite{roesler2026wiloplusplus} and the reception of native LoRa demonstrated by Zhou et al.~\cite{zhou2026scanning}. The latter uses spectral scanning capabilities exposed by commodity Wi-Fi chips~\cite{rayanchu2011airshark,zhou2025spectralscan,linuxath10kspectral}.
Our receiver uses a convolutional neural network (CNN) trained on emulated waveforms, jointly estimates packet start and carrier frequency offset (CFO), and uses a cyclic redundancy check (CRC) to select a valid decoded message.
In this combined link, CCK only approximates the target LoRa-like chirps, while the immutable Wi-Fi PHY and MAC headers and frame check sequences (FCSs) of successive frames interrupt their structure.
Moreover, the receiver observes only coarse fast Fourier transform (FFT) powers rather than complex baseband samples.

Our contribution is the design and waveform-level evaluation of this Wi-Fi-to-Wi-Fi fallback.
We simulate four-byte application messages and compare three \system{} profiles with spreading factors (SFs) 8, 9, and 10 against three Wi-Fi modes and two native LoRa references.
With gap-free spectral scanning, the selected profiles tolerate 11--17.5~dB more attenuation than 802.11b direct-sequence spread spectrum (DSSS) at 1~Mbps in additive white Gaussian noise (AWGN) and 5--15~dB more in static IEEE 802.11 Task Group ax (TGax) multipath channel models B, D, and E at 95\% empirical packet delivery ratio (PDR).
In separate AWGN tests with the SF10 reference profile (1.625~MHz, 16 chirp classes), the CFO search raises PDR from 68.9\% to 98.0\% at $-121.85$~kHz CFO and $-114.5$~dBm received power.
This reference profile also reaches 95\% PDR with sparse scanning every 76.8~$\mu$s, at an 8.5~dB increase in the sampled SNR threshold relative to 12.8~$\mu$s reports.
The attenuation gain comes at the cost of longer radio-frequency (RF) airtime, with 13.44--182.24~ms per message for the selected profiles versus 0.48~ms for 802.11b DSSS at 1~Mbps.
For an illustrative outdoor scenario in Munich, a ray-tracing projection using Sionna RT estimates 27.2--49.7\% more covered area for the selected profiles than for 802.11b DSSS (1~Mbps) at a 75\% PDR target.
\section{Related Work}\label{sec:related_work}

\paragraph{Waveform emulation.}
WEBee establishes that a Wi-Fi transmitter can emulate a ZigBee waveform by choosing its payload bits~\cite{li2017webee}. 
WIDE improves Wi-Fi-to-ZigBee reliability by selecting among phase sequences that represent the same ZigBee symbol~\cite{guo2019wide}. 
WEB takes a probabilistic approach, using the distribution of emulation errors to choose Wi-Fi payloads for a BLE receiver~\cite{guo2021web}. 
For LoRa, Wi-Lo uses 802.11b CCK to synthesize chirps, and Wi-Lo++ extends the emulation across multiple CCK frames~\cite{gawlowicz2022wilo,roesler2026wiloplusplus}. 
WiRa uses an 802.11ax resource unit and frame aggregation to emulate longer LoRa frames, while WeRa uses 802.11n subcarrier selection and mitigates distortions due to the cyclic prefix~\cite{xia2022wira,lv2026wera}. 
These four designs target a native LoRa receiver. 
\system{} uses a Wi-Fi decoder with a chirp alphabet suited to the scanner's frequency resolution and a CNN trained on emulated frames.

\paragraph{Cross-technology reception on Wi-Fi.}
XFi recovers data from LoRa or ZigBee transmissions that overlap a Wi-Fi packet by analyzing the payload returned by the Wi-Fi demodulator~\cite{liu2020xfi}. 
Gao et al. apply the same reception principle to LoRa and IEEE 802.11ax~\cite{gao2026lofi}. 
Zhou et al. extract native LoRa data directly from Wi-Fi spectral scans and refine packet timing by tracking the strongest frequency bin~\cite{zhou2026scanning}. 
In \system{}, the CCK waveform itself carries the overlay message. 
To estimate the packet start and frequency offset, the receiver compares the measured spectra with the expected pattern at the beginning of the packet, testing different alignments in time and frequency.

\paragraph{Range extension.}
LongBee extends Wi-Fi-to-ZigBee CTC by concentrating transmit power and using transition coding to improve receiver sensitivity~\cite{li2018longbee}. 
L2X de-spreads LoRa chirps over the air, allowing devices such as Wi-Fi receivers to recover the data from received signal strength measurements~\cite{tong2022despreading}.
For the Wi-Fi-to-Wi-Fi fallback, the evaluation in Section~\ref{sec:evaluation} uses a common received-power reference to compare the additional attenuation tolerance with the airtime needed per application message. 
It also examines how static multipath, carrier-frequency offset, and missing spectral reports affect reception.

\section{LoWiLay Design}\label{sec:phy_overlay_design}
We consider a point-to-point link between two single-antenna Wi-Fi nodes
operating in the 2.4~GHz band.
The transmitter must be able to configure the Wi-Fi chipset to transmit in 802.11b CCK mode at a fixed rate of 11~Mbps and control the CCK payload bits.
We assume it can send a contiguous frame train by suppressing random backoff and interframe spacing within the train.
The receiver requires access to spectral-scan power reports, such as those exposed by the Linux \texttt{ath10k} driver~\cite{linuxath10kspectral}.

\subsection{LoWiLay at a Glance}
\begin{figure}[t]
  \centering
  \resizebox{\columnwidth}{!}{
\begin{tikzpicture}[x=1cm,y=1cm,font=\scriptsize,
    lwflow/.style={-{Stealth[length=3.5pt,width=3pt]},line width=.55pt},
    lwlearn/.style={lwflow,dashed,draw=orange!70!black},
    lwbase/.style={draw=gray!70,fill=gray!9,rounded corners=2pt,
      align=center,inner sep=3pt,minimum height=.75cm},
    lwadapt/.style={lwbase,draw=orange!80!black,fill=orange!14,line width=.7pt},
    lwio/.style={lwbase,fill=blue!7},
    lwhdr/.style={draw=gray!65,fill=gray!25},
    lwpayload/.style={draw=gray!65,fill=gray!7},
    lwchirp/.style={draw=orange!80!black,line width=.7pt},
    lwtitle/.style={anchor=west,font=\scriptsize\bfseries}]
  \tikzset{pics/lwnode/.style={code={
    \fill[gray!75!black,rounded corners=1pt] (-.35,0) rectangle (.35,.22);
    \draw[gray!75!black,line width=.8pt] (-.25,.22) -- (-.33,.61);
    \draw[gray!75!black,line width=.8pt] (.25,.22) -- (.33,.61);
    \foreach \dx in {-.23,-.13,-.03}
      \fill[green!55!black] (\dx,.11) circle (.02);
  }}}
  \newcommand{\lwchirptrace}[5]{%
    \begin{scope}
      \clip (#1,#2) rectangle ++(#3,#4);
      \draw[lwchirp] (#1,{#2+#5*#4})
        -- ({#1+.24*(1-#5)*#3},{#2+(#5+.30*(1-#5))*#4})
        -- ({#1+.55*(1-#5)*#3},{#2+(#5+.49*(1-#5))*#4})
        -- ({#1+(1-#5)*#3},{#2+#4});
      \draw[lwchirp] ({#1+(1-#5)*#3},#2)
        -- ({#1+(1-.58*#5)*#3},{#2+.50*#5*#4})
        -- ({#1+(1-.25*#5)*#3},{#2+.69*#5*#4})
        -- ({#1+#3},{#2+#5*#4});
    \end{scope}}

  \node[lwtitle] at (0,8.0) {(a) PHY overlay through emulated LoRa-like chirps};
  \node[lwio,minimum width=1.35cm,minimum height=.65cm] (input) at (.75,7.3)
    {IoT\\message};
  \pic at (2.7,7.13) {lwnode};
  \pic at (7.65,7.13) {lwnode};
  \node[align=center,anchor=north] at (2.7,7.07)
    {Wi-Fi node $A$\\CCK emulation};
  \node[align=center,anchor=north] at (7.65,7.07)
    {Wi-Fi node $B$\\spectral decoding};
  \draw[lwflow] (input.east) -- (2.24,7.3);
  \draw[lwflow] (3.17,7.42) -- (7.17,7.42)
    node[midway,above=2pt] {train of 802.11b CCK frames}
    node[midway,below=2pt] {};
  \draw[gray!45] (0,6.4) -- (8.6,6.4);

  \node[lwtitle] at (0,6.15) {(b) Transmitter: CCK approximation with Wi-Fi header/FCS distortions};
  \node[align=right,anchor=east] at (1.05,5.45) {Wi-Fi\\frames};
  \node[align=right,anchor=east] at (1.05,4.55) {Emulated\\chirps\\[-2pt]{\tiny }};
  \foreach \f in {0,1}{
    \pgfmathsetmacro{\xo}{1.15+3.45*\f}
    \node[gray!65!black] at ({\xo+1.63},5.86) {frame \the\numexpr\f+1\relax};
    \draw[lwhdr] (\xo,5.17) rectangle ++(.70,.55)
      node[midway,align=center] {Wi-Fi\\hdr};
    \draw[lwpayload] ({\xo+.70},5.17) rectangle ++(2.08,.55)
      node[midway] {CCK payload};
    \draw[lwhdr] ({\xo+2.78},5.17) rectangle ++(.55,.55)
      node[midway] {FCS};
    \draw[lwhdr] (\xo,4.37) rectangle ++(.70,.55);
    \draw[lwpayload] ({\xo+.70},4.37) rectangle ++(2.08,.55);
    \draw[lwhdr] ({\xo+2.78},4.37) rectangle ++(.55,.55);
    \lwchirptrace{\xo+.70}{4.37}{.69}{.55}{.25}
    \lwchirptrace{\xo+1.39}{4.37}{.69}{.55}{.70}
    \lwchirptrace{\xo+2.08}{4.37}{.69}{.55}{.45}
  }
  \node at (8.26,5.45) {$\cdots$};
  \node at (8.26,4.65) {$\cdots$};
  \node[lwadapt,minimum width=4.0cm,minimum height=.60cm] (training) at (5.8,3.7)
    {Offline CNN training on\\emulated frame trains};
  \draw[lwlearn] (3.12,4.35) -- (3.12,3.7) -- (training.west);
  \node[anchor=east,font=\tiny] at (3.0,3.95) {};
  \draw[gray!45] (0,3.2) -- (8.6,3.2);

  \node[lwtitle] at (0,2.95) {(c) Receiver: spectral-scan decoding};
  \node[lwbase,text width=1.25cm,inner sep=2pt] (scan) at (.75,2.15)
    {Spectral\\powers};
  \node[lwadapt,text width=1.65cm,inner sep=2pt] (preamble) at (2.45,2.15)
    {Timing/CFO\\acquisition};
  \node[lwadapt,text width=2.35cm,inner sep=2pt] (starts) at (4.88,2.15)
    {Up to 3 starts\\per alignment\\$\hat t_0-T_s,\ \hat t_0,\ \hat t_0+T_s$};
  \node[lwadapt,text width=1.4cm,inner sep=2pt] (cnn) at (7.6,2.15)
    {Chirp CNN\\($C$ classes)};
  \draw[lwflow] (scan) -- (preamble);
  \draw[lwflow] (preamble) -- (starts);
  \draw[lwflow] (starts) -- (cnn);
  \draw[lwlearn] (training.east) -- (8.1,3.7) -- (8.1,3.3)
    -- (7.6,3.3) -- (cnn.north)
    node[pos=.44,left=2pt,font=\tiny] {};
  \node[lwbase,text width=1.75cm,inner sep=2pt] (rs) at (7.6,.95)
    {Regroup bits\\RS decoding};
  \node[lwadapt,text width=2.3cm,inner sep=2pt] (selection) at (4.88,.95)
    {CRC checks and\\message recovery};
  \node[lwio,text width=1.6cm,inner sep=2pt] (output) at (2.0,.95)
    {Application\\message};
  \draw[lwflow] (cnn) -- (rs);
  \draw[lwflow] (rs) -- (selection);
  \draw[lwflow] (selection) -- (output);
\end{tikzpicture}}
  \caption{\system{} processing chain with $C$ data-chirp classes per profile. CCK emulation builds on Wi-Lo++~\cite{roesler2026wiloplusplus} and spectral-scan reception on Zhou et al.~\cite{zhou2026scanning}.}
  \Description{Two Wi-Fi nodes communicate using a train of CCK frames that approximate chirps. The receiver uses spectral power reports for acquisition, chirp classification, and message recovery.}
  \label{fig:overview}
  \vspace{-8pt}
\end{figure}
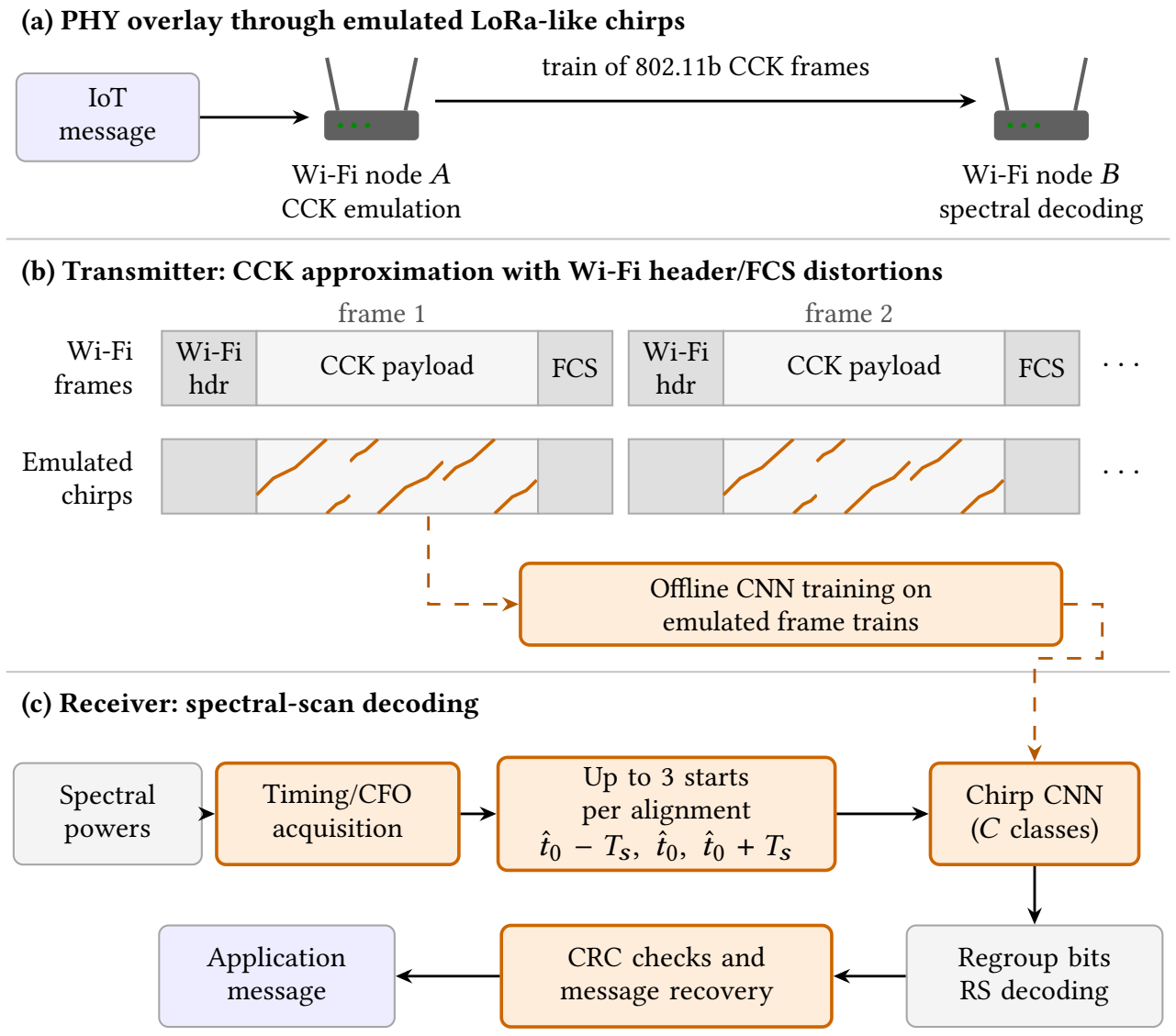

Figure~\ref{fig:overview}(a) shows the link from Wi-Fi node $A$ to node $B$.
Node $A$ encodes each message of $N$ application bytes into one \system{} packet and emulates its LoRa-like chirps with a train of Wi-Fi CCK frames, as shown in Fig.~\ref{fig:overview}(b).
Wi-Fi headers and FCSs interrupt the chirp pattern. We train the CNN offline on spectral scans of the emulated frame trains to capture these distortions.
At node $B$, the receiver uses spectral scans to acquire the packet, classifies the data chirps with the CNN, and recovers the message through Reed--Solomon (RS) decoding and CRC checks (Fig.~\ref{fig:overview}(c)).

\subsection{Transmitter}\label{sub:transmitter}

\paragraph{Message encoding.}
The \system{} sender prepends a two-byte sequence number to the $N$ application bytes, computes a 16-bit cyclic redundancy check (CRC16) over both fields, and appends the checksum.
The sender uses the same Reed--Solomon code, RS(15,9) over GF(16), for every chirp-class configuration. Each RS symbol represents one of 16 field elements, so the sender splits the resulting $N+4$ bytes into four-bit groups.
The encoder adds six parity symbols to each block of nine information symbols, allowing the decoder to correct up to three RS symbol errors per codeword.
For $N=4$, the eight-byte message contains 16 four-bit symbols before padding. The sender adds two zero-valued padding symbols to form two blocks of nine encoder inputs. Encoding produces two 15-symbol codewords, for a total of 30 coded RS symbols or 120 coded bits.

\paragraph{LoRa-like target frame.}\label{par:lora_like_target_frame_}
As in LoRa, a data chirp is a cyclic shift of a base upchirp that sweeps across bandwidth $B$ in $T_s=2^{\mathrm{SF}}/B$ seconds.
For shift index $s$, the starting frequency relative to the chirp-band center is $f_s=-B/2+sB/2^{\mathrm{SF}}$~\cite{xu2022loraphy}.
Adjacent shifts therefore differ in starting frequency by $B/2^{\mathrm{SF}}$.
Closely spaced shifts can be difficult to distinguish from spectral power reports.
The Wi-Fi spectral scanner uses a 256-point FFT at 20~MS/s, which gives a bin spacing of $20\,\mathrm{MHz}/256=78.125\,\mathrm{kHz}$ (Table~\ref{tab:waveform_scanner}). This is also the FFT size and subcarrier spacing of the 20~MHz IEEE 802.11ax HE data field~\cite{ieee80211-2024}.
Following the reduced chirp alphabet of Zhou et al.~\cite{zhou2026scanning}, \system{} selects $C$ evenly spaced shifts.
Its reference profiles use $B=1.625$~MHz and $C=16$.
The codebook partitions the $2^{\mathrm{SF}}$ possible shift indices into $C$ equal groups and selects the center index $(c+1/2)2^{\mathrm{SF}}/C$ for class $c\in\{0,\ldots,C-1\}$.
At SF8 with $C=16$, classes 0 and 1 therefore use shift indices 8 and 24.
At fixed bandwidth, fewer classes increase the frequency separation $B/C$ between neighboring classes while reducing the number of coded bits each chirp carries.
After RS encoding, the transmitter regroups the coded bit stream into blocks of $\log_2 C$ bits and maps each block to one chirp class.
For a four-byte application message, the same 120 coded bits occupy 30 data chirps with 16 classes or 60 data chirps with four classes.

\begin{figure}[t]
  \centering
  \resizebox{0.9\columnwidth}{!}{
\begin{tikzpicture}[x=1cm,y=1cm,font=\scriptsize,
    field/.style={draw=gray!70,line width=.55pt,minimum height=1.05cm,
      align=center,inner sep=2pt},
    flow/.style={-{Stealth[length=3pt,width=2.5pt]},line width=.5pt}]
  \path[draw=gray!70,fill=blue!8] (0,0) rectangle (1.6,1.05);
  \path[draw=gray!70,fill=orange!14] (1.6,0) rectangle (3.5,1.05);
  \path[draw=gray!70,fill=blue!8] (3.5,0) rectangle (5.75,1.05);
  \path[draw=gray!70,fill=green!8] (5.75,0) rectangle (8.5,1.05);
  \node[align=center,text width=1.42cm] at (.8,.525)
    {Preamble\\8 upchirps};
  \node[align=center,text width=1.72cm] at (2.55,.525)
    {SYNC\\2 upchirps};
  \node[align=center,text width=2.07cm] at (4.625,.525)
    {Start delimiter\\2.25 downchirps};
  \node[align=center,text width=2.57cm] at (7.125,.525)
    {RS-coded data chirps\\$\log_2 C$ bits/chirp};
  \draw[flow] (0,-.18) -- (8.5,-.18);
  \node[anchor=north east,font=\scriptsize] at (8.5,-.21) {time};
\end{tikzpicture}}
  \vspace{-8pt}
  \caption{LoRa-like PHY overlay frame used by \system{} before CCK emulation.}
  \Description{From left to right, the frame contains eight preamble upchirps, two sync upchirps, a delimiter of two and one-quarter downchirps, and Reed--Solomon-coded data chirps.}
  \label{fig:direct_chirp_frame}
  \vspace{-8pt}
\end{figure}
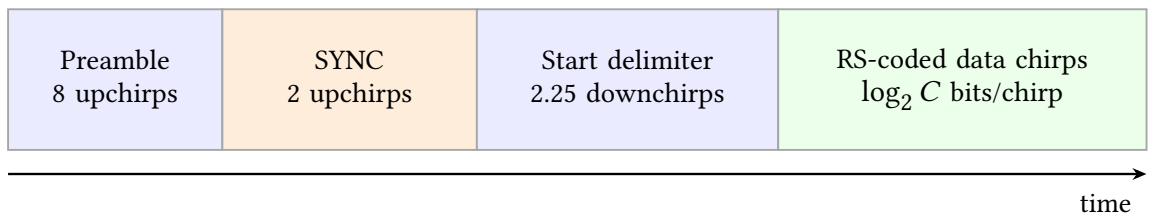

The acquisition prefix in Fig.~\ref{fig:direct_chirp_frame} follows the LoRa PHY structure of a preamble, a sync word, and a start-frame delimiter~\cite{zhou2026scanning}.
It uses eight unshifted upchirps for detection, two SYNC upchirps with \system{} shift indices $9\cdot2^{\mathrm{SF}-5}$ and $17\cdot2^{\mathrm{SF}-5}$, and a delimiter of 2.25 downchirps.
At $12.25T_s$, the frame continues directly with the data chirps. They carry the \system{}-specific RS-coded message described above, whose format is independent of LoRaWAN.
The application payload length and the configured class count determine how many data chirps the receiver expects.

\paragraph{CCK waveform emulation.}
\system{} uses the Wi-Lo mapper to turn the target chirp waveform into Wi-Fi payload bits. The mapper compares each eight-sample segment of the target waveform with the valid CCK codewords.
It picks the codeword with the largest real part of the inner product and derives the corresponding Wi-Fi payload bits~\cite{gawlowicz2022wilo,roesler2026wiloplusplus}.
When the bits span multiple Wi-Fi frames, the transmitter model places the frames back to back. Each frame retains its PLCP preamble and header, MAC header, and FCS.
For a four-byte application payload, the reference profiles use three, five, and nine 802.11b CCK (11~Mbps) frames for SF8, SF9, and SF10, respectively, with a maximum PSDU length of 4\,095~bytes.
Wi-Fi headers and FCSs interrupt the chirp waveform. 
For each reference profile, \system{} searches frame lengths and target waveform offsets that reduce overlap with the synchronization region and limit the number of affected data chirps.
%
%
%
All transmitted headers, fill samples, and FCSs count toward RF airtime.

\subsection{Receiver}\label{sub:receiver}
The receiver recovers application messages from Wi-Fi spectral scans.
Section~\ref{sec:cfo_acquisition} explains how it detects the packet start and compensates for CFO.

\begin{enumerate}[leftmargin=*]
  \item \emph{Spectral scanning.}
  The Wi-Fi radio supplies timestamped spectral scans. Each scan contains
  one power value per FFT bin. The receiver buffers the reports in a capture window. To test a candidate start, the window must extend from that start through the acquisition prefix and the last expected data chirp. The packet duration depends on the chirp duration and the number of data chirps.

  \item \emph{Packet acquisition.}
  Packet acquisition is blind. The receiver finds candidate packet starts and frequency alignments by matching the buffered scans against the known acquisition prefix. It estimates the start from the scans without knowing when the packet arrived or where its arrival falls within the scanner's report schedule.

  \item \emph{Symbol classification.}
  For each candidate packet start and frequency alignment, the receiver extracts the configured number of data chirps following the $12.25T_s$ prefix.
  Following Zhou et al.~\cite{zhou2026scanning}, it represents each data chirp on a grid of 128 uniformly spaced time positions. The grid always has 128 positions, and their spacing scales with the chirp duration set by SF and bandwidth.
  It estimates the power at these positions by interpolating between the available scan reports in each frequency bin, including across gaps caused by missing reports.
  \system{} normalizes the powers at each time position and interpolates them to 40 frequency positions, forming a $128\times40$ image. 
  Each \system{} configuration has a separate CNN with three convolutional layers, trained on spectral scans of the emulated CCK frame trains and their distortions. Its $C$ outputs correspond to the data-chirp classes, so each classification yields $\log_2 C$ coded bits per data chirp.

  \item \emph{Message recovery.}
  For each trial packet start and frequency alignment, the receiver concatenates the classified data-chirp bits, regroups them into four-bit RS symbols, decodes them, and checks the recovered message's CRC16.
  The receiver delivers the sequence number and application bytes of the CRC-valid message selected by the rule in Section~\ref{sec:cfo_acquisition}.
\end{enumerate}

\subsection{Joint Timing and CFO Acquisition}\label{sec:cfo_acquisition}
\begin{figure}[t]
  \centering
  \includegraphics[width=\columnwidth]{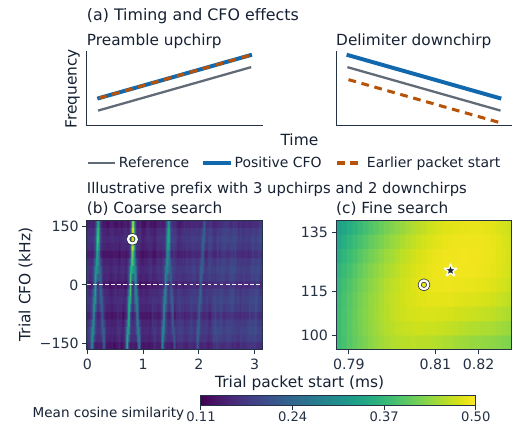}
  \caption{Joint timing and CFO acquisition. (a) Chirp shifts. (b,c) Coarse and
  fine scores for a synthetic prefix of three upchirps and two downchirps at
  $+121.85$~kHz CFO. The circle and star mark the maxima.}
  \Description{The schematic contrasts frequency and timing shifts on upchirps and downchirps. Two heat maps mark the best-scoring combinations of start time and frequency offset on coarse and fine grids.}
  \label{fig:joint_timing_cfo}
  \vspace{-8pt}
\end{figure}

On the linear portion of an upchirp, a carrier-frequency offset (CFO) can
produce the same apparent frequency shift as a packet-start error.
At a fixed scan time, a CFO shifts upchirps and downchirps by the same
amount, whereas a packet-start error shifts their apparent frequencies in
opposite directions~\cite{xhonneux2022lorasync} (Fig.~\ref{fig:joint_timing_cfo}(a)).
\system{} estimates packet start and CFO jointly by matching the full
acquisition prefix to the measured FFT powers.
Zhou et al.~\cite{zhou2026scanning} refine timing from the trajectory of the strongest frequency bin. 
We compare powers across multiple bins and also search for CFO.

For a trial CFO $\delta$, the receiver aligns each scan with the expected frequencies. 
It takes the measured power at $f+\delta$ as the aligned power at frequency $f$, interpolating linearly between adjacent FFT bins. 
For a trial packet start, the receiver uses the scan timestamps to look up the expected power vectors at the corresponding times within the prefix. 
It scores each start and CFO pair by the mean cosine similarity of the aligned and expected power vectors across the preamble, sync chirps, and downchirps.
In the configuration sweep and sparse-scanning experiments, the score averages over the available reports whose FFT windows fall entirely within the trial prefix, counting each report once.

A coarse grid finds the best-scoring pair.
A finer grid around that pair refines the packet start and CFO
(Fig.~\ref{fig:joint_timing_cfo}(b) and (c)).
The receiver also runs a timing search with CFO fixed at zero. 
Each search has its own detection threshold.
For each spreading factor and scan schedule in the sparse-scanning evaluation (Section~\ref{sec:scan_timing}), we calibrate both thresholds on noise-only captures and fix them before testing. 
The calibration targets a 1\% probability of either search declaring a detection in a noise-only capture, with half of this false-alarm budget allocated to each search.

For each frequency alignment, the receiver tries up to three starts, the best estimate and the starts one chirp earlier and later. 
The extra starts address ambiguities caused by repeated preamble chirps. 
Each candidate must meet the detection threshold, and its expected packet
end must fall within the capture window.
In the sparse-scanning experiments, the receiver checks this condition against the end of the captured sample buffer. A gap after the last FFT report can therefore still fall within the capture window.
The receiver applies the same CNN, RS decoder, and CRC check to each candidate. 
The receiver accepts a result for a frequency alignment only when the CRC-valid decodes contain exactly one distinct message. 
If two trial starts yield different CRC-valid messages, the receiver discards the result for that alignment as ambiguous.
A message decoded at the nominal frequency takes priority. 
The receiver uses the message from the joint search when the timing-only search yields no result.

\section{Evaluation}\label{sec:evaluation}

\subsection{Simulation methodology}\label{sub:simulation_methodology}
We evaluate \system{} using waveform-level simulations.
MATLAB with WLAN Toolbox generates the complete transmitted waveforms while Python performs spectral-scan processing and CNN training and inference.
Each trial carries four new application bytes, a two-byte sequence number, and CRC16. 
PDR counts messages whose recovered sequence number and payload exactly match the transmitted message. 
RF airtime includes all transmitted PHY/MAC headers, padding, and FCSs.

We assume ideal frequency and sampling clocks. In the CFO experiment (Section~\ref{sec:cfo}), we introduce a controlled carrier-frequency offset and compare reception with CFO correction enabled and disabled.

The flat AWGN reference and the static multipath channels both use a temperature of $T=290$~K and a receiver noise figure of 3~dB.
This gives a noise floor of $\approx-98$~dBm in a 20~MHz reference bandwidth.
We define the corresponding signal-to-noise ratio (SNR) as
\begin{equation}
 \mathrm{SNR}_{20}=\frac{P_r}{N_0 B_{\mathrm{ref}}},
 \qquad B_{\mathrm{ref}}=20~\mathrm{MHz},
 \label{eq:snr}
\end{equation}
where $P_r$ is the total received RF power before filtering in watts and
$N_0$ includes the noise figure.
%
%
All methods under study use the same noise power spectral density. 
Each receiver's filtering determines the noise power passed to its decoder, and 20~MHz serves only as a common reference for the plotted SNR.

Table~\ref{tab:waveform_scanner} summarizes the \system{} configuration and the simulation parameters.
To accommodate the frequency placement without aliasing, we interpolate the full 11~MS/s CCK waveform to 44~MS/s, translate it in frequency, apply the receiver filter, and convert it to 20~MS/s by bandlimited resampling.
The shift places the emulated waveform relative to the scanner center. The 1.625~MHz, 16-class reference profiles used in the CFO and scan-timing experiments use a $-9$~MHz shift. The configuration sweep and the subsequent AWGN and multipath tests of the selected profiles use $-7$~MHz. The outdoor coverage projection uses the PDR curves of those selected profiles.
The spectral scanner computes one 256-bin power spectrum over the 20~MHz channel per nonoverlapping 12.8~$\mu$s FFT window.
The AWGN, multipath, and CFO experiments retain every spectral-scan report. The outdoor coverage projection in Section~\ref{sec:coverage} also uses PDR curves obtained with gap-free scanning.
The spectral-scan timing study in Section~\ref{sec:scan_timing} models sparse scanning by omitting selected reports from the same FFT grid and preserving the timestamps of the remaining reports.
The receiver's spectral-scanner model keeps report timestamps on the FFT grid and omits report-time jitter and additional losses from automatic gain control (AGC) and quantization.
We model a transmitter capable of sending Wi-Fi frames back to back within a train, with zero interframe spacing and backoff.
These assumptions isolate waveform and receiver behavior from hardware timing and channel-access limitations, discussed in Section~\ref{sec:discussion_and_future_work}.

\begin{table}[t]
  \caption{Waveform and spectral-scan simulation parameters.}
  \label{tab:waveform_scanner}
  \centering
  \small
  \setlength{\tabcolsep}{3pt}
  \begin{tabular}{@{}p{0.38\columnwidth}p{0.58\columnwidth}@{}}
    \toprule
    Parameter & Value \\
    \midrule
    Emulating Wi-Fi mode & 802.11b CCK (11~Mbps) \\
    PLCP format / duration & Short; 96~$\mu$s for preamble \& PHY header \\
    Generator / reconstruction & 11 / 44~MS/s \\
    Frequency shift & $-9$ or $-7$~MHz relative to scanner center \\
    Receiver filter & 2\,049-tap Kaiser low-pass, $\beta=8.6$, cutoff 9.9~MHz \\
    Scanner sampling rate & 20~MS/s \\
    Scanner bandwidth / bins & 20~MHz / 256 \\
    FFT-bin spacing & 78.125~kHz \\
    Report interval / rate & 12.8~$\mu$s / 78\,125 reports/s \\
    \bottomrule
  \end{tabular}
\end{table}

Known symbol boundaries are used for supervised training and for the separate diagnostic in Section~\ref{sec:scan_timing}.
We calibrate detection thresholds per configuration on independent noise-only captures. Missing reports change which observations enter the acquisition score, so we recalibrate the thresholds separately for each tested scan schedule using the procedure in Section~\ref{sec:cfo_acquisition}.

%
%
%
%

\begin{figure*}[t]
  \centering
  \includegraphics[width=0.94\textwidth]{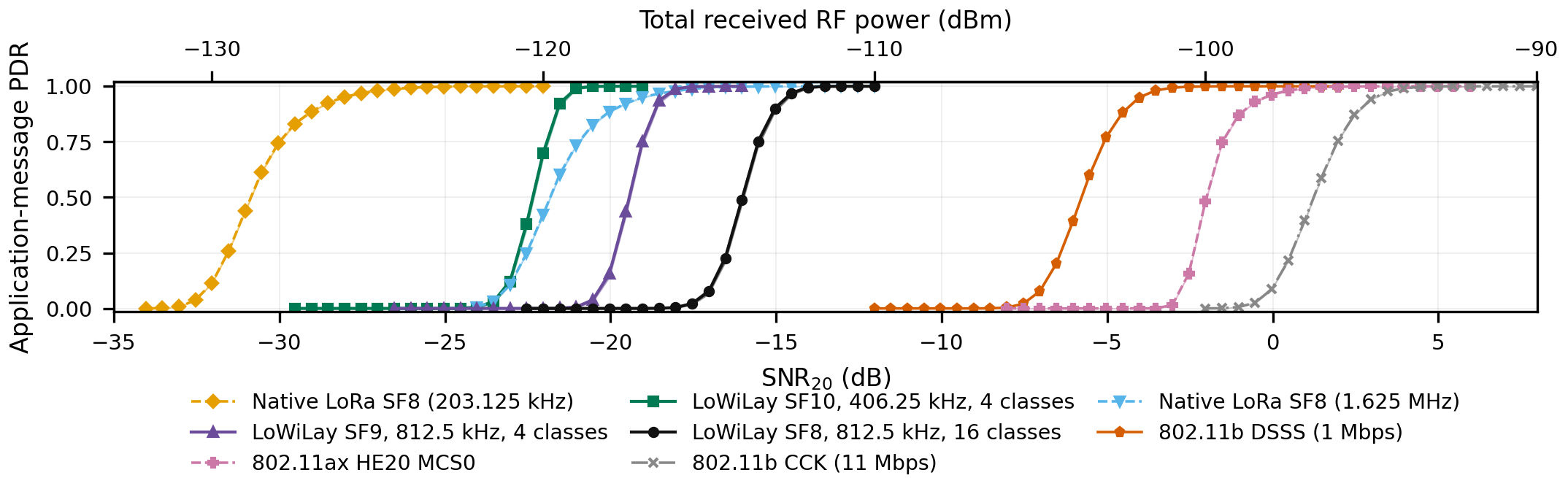}
  \caption{Application-message PDR in AWGN for four-byte payloads. Shaded bands show exact pointwise 95\% confidence intervals.}
  \Description{Delivery probability rises with received power. All three LoWiLay profiles reach the 95 percent target at lower powers than the three standard Wi-Fi modes.}
  \label{fig:pdr}
  \vspace{-8pt}
\end{figure*}

%
%
\subsection{Reference modes}
The Wi-Fi references are \emph{802.11b DSSS (1~Mbps)} with a long preamble, \emph{802.11b CCK (11~Mbps)} with a short preamble, and \emph{802.11ax HE20 MCS0}. 
HE20 uses a 20~MHz channel, one spatial stream, low-density parity-check (LDPC) coding, a long guard interval, and a 2$\times$ HE long training field.
For a fair comparison, the Wi-Fi references use preamble-based channel estimation and equalization. 

Two native LoRa references use SF8, bandwidths of 1.625~MHz and 203.125~kHz, native code rate 4/5, an eight-symbol preamble, an explicit header, and a native payload CRC. 
The MATLAB LoRaPHY implementation from Xu et al.~\cite{xu2022loraphy} is used to generate and decode these signals, including filtering, dechirping, FFT peak detection, and native decoding. 
They carry the same eight-byte overlay message, i.e. four application bytes, two-byte sequence number, and CRC16.
%
%

%
%
\subsection{Attenuation tolerance under AWGN}\label{sec:results}
Figure\,\ref{fig:pdr} compares three LoWiLay profiles selected from the Pareto front in Fig.~\ref{fig:airtime_frontier} with the Wi-Fi and native LoRa references in AWGN at zero CFO. The three profiles are SF8 with 812.5~kHz and 16 classes, SF9 with 812.5~kHz and four classes, and SF10 with 406.25~kHz and four classes.
We use AWGN-trained CNNs and 2\,000 independent test messages per power point for each \system{} profile. The Wi-Fi and native LoRa references use 50\,000 messages per point.
On the 0.5~dB grid, the lowest sampled received powers with at least 95\% PDR are $-112.5$, $-116$, and $-119$~dBm, respectively.
These thresholds give attenuation reserves of 11, 14.5, and 17.5~dB over 802.11b DSSS (1~Mbps) at $-101.5$~dBm.
The native LoRa references first reach 95\% PDR at $-117$~dBm for 1.625~MHz and $-126$~dBm for 203.125~kHz. 
This bandwidth reduction provides a 9~dB gain in the native-LoRa comparison, at eight times the RF airtime. 
Table~\ref{tab:thresholds} reports all profiles in threshold order.

\begin{table}[t]
  \caption{First sampled $P_r$ with $\geq$ 95\% PDR and RF airtime per four-byte application message.}
  \label{tab:thresholds}
  \centering
  \small
  \begin{tabular}{lrr}
    \toprule
    Scheme & $P_r$ (dBm) & RF airtime (ms) \\
    \midrule
    Native LoRa SF8, 203.125 kHz & $-126$ & 44.4258 \\
    \system{} SF10, 406.25 kHz, 4 classes & $-119$ & 182.2400 \\
    Native LoRa SF8, 1.625 MHz & $-117$ & 5.5532 \\
    \system{} SF9, 812.5 kHz, 4 classes & $-116$ & 45.6538 \\
    \system{} SF8, 812.5 kHz, 16 classes & $-112.5$ & 13.4371 \\
    802.11b DSSS (1 Mbps) & $-101.5$ & 0.4800 \\
    802.11ax HE20 MCS0 & $-98$ & 0.0976 \\
    802.11b CCK (11 Mbps) & $-94.5$ & 0.1222 \\
    \bottomrule
  \end{tabular}
\end{table}

\subsection{RF airtime and application goodput}
The selected \system{} profiles occupy 13.44, 45.65, and 182.24~ms of RF airtime, compared with 0.48~ms for 802.11b DSSS (1~Mbps).
If every message is delivered (100\% PDR), these profiles deliver 2.38, 0.70, and 0.18~kbit of application data per second of RF airtime, respectively.
This airtime-based goodput accounts for channel coding and all transmitted headers, but excludes MAC-layer overhead such as channel-access delay, interframe spaces, feedback, and retransmissions, as well as software processing time.
%
%
\system{} thus demonstrates a low-rate fallback solution below the Wi-Fi sensitivity rather than a throughput advantage over an operational conventional Wi-Fi link.

%
%
%
%

\subsection{Attenuation--airtime trade-off}\label{sec:configuration_tradeoff}
We evaluate 48 \system{} profiles spanning SF8--10, chirp bandwidths of 203.125, 406.25, 812.5, and 1\,625~kHz, and 2, 4, 8, or 16 data-chirp classes.
All profiles carry four application bytes and use the same RS code.
At fixed SF and bandwidth, fewer classes carry fewer coded bits per chirp, so the transmitter needs a longer Wi-Fi frame train to emulate the data chirps.
We test each profile in AWGN at zero CFO with a separately trained CNN, all spectral-scan reports retained, and a common $-7$~MHz shift relative to the scanner center.
Around the PDR transition, we test 2\,000 independent messages at each received power on a 0.25~dB grid.

\begin{figure}[t]
  \centering
  \includegraphics[width=0.8\columnwidth]{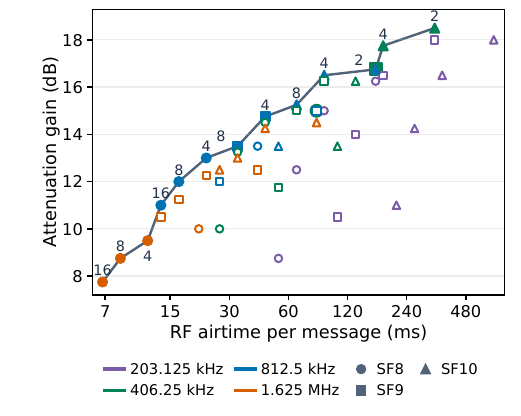}
  \vspace{-8pt}
  \caption{Attenuation gain over 802.11b DSSS (1~Mbps) at 95\% PDR
  versus airtime. Labels give the number of chirp classes. The line
  connects the Pareto-optimal profiles.}
  \Description{A scatter plot shows the attenuation gain and airtime of the tested profiles. The Pareto frontier traces the best observed trade-offs, with larger gains at longer airtimes.}
  \label{fig:airtime_frontier}
  \vspace{-4pt}
\end{figure}

Figure~\ref{fig:airtime_frontier} uses the lowest sampled received power with at least 95\% empirical PDR for each profile.
With four classes and 45.7~ms of airtime, SF9 at 812.5~kHz reaches this target at $-116.25$~dBm and SF10 at 1.625~MHz at $-115.75$~dBm.
At SF10 with four classes, halving the bandwidth from 1.625~MHz to
812.5~kHz doubles airtime to 91.2~ms and lowers the sampled threshold by
2.25~dB to $-118.0$~dBm, a 16.5~dB attenuation gain over 802.11b DSSS (1~Mbps).
The lowest sampled threshold is $-120.0$~dBm with SF10, 406.25~kHz, and
two classes, yielding an 18.5~dB gain at 333.5~ms of airtime.
The lower bound of its pointwise 95\% confidence interval first reaches 95\% PDR at $-119.75$~dBm.

\subsection{Reception in indoor multipath}
\label{sec:multipath}
To test reception beyond a flat AWGN channel, we evaluate \system{} using \texttt{wlanTGaxChannel} models B, D, and E.
We use static non-line-of-sight (NLOS), SISO channels and hold each channel realization fixed for the full transmission of one application message. For \system{}, this spans the entire train of Wi-Fi frames.
Table~\ref{tab:tgax_profiles} summarizes their nominal power-delay profile (PDP) characteristics, including root-mean-square (RMS) delay spread~\cite{mathworkstgaxchannel}.
The channel acts on the full transmitted waveform before receiver filtering.
Here $P_r$ is the ensemble-mean received RF power. Individual channel realizations retain their power variations.
Noise is simulated as in the AWGN-only case ($T=290$~K, NF=3~dB).
\begin{table}[t]
  \caption{TGax profile characteristics in NLOS setting.}
  \label{tab:tgax_profiles}
  \centering
  \small
  \setlength{\tabcolsep}{3pt}
  \begin{tabular}{@{}lccc@{}}
    \toprule
    Parameter & Model B & Model D & Model E \\
    \midrule
    Typical setting & Residential & Office & Large office \\
    Nominal RMS delay spread (ns) & 15 & 50 & 100 \\
    Maximum excess delay (ns) & 80 & 390 & 730 \\
    PDP taps & 9 & 18 & 18 \\
    Clusters & 2 & 3 & 4 \\
    \bottomrule
  \end{tabular}
\end{table}

\begin{figure}[t]
  \centering
  \includegraphics[width=0.95\columnwidth]{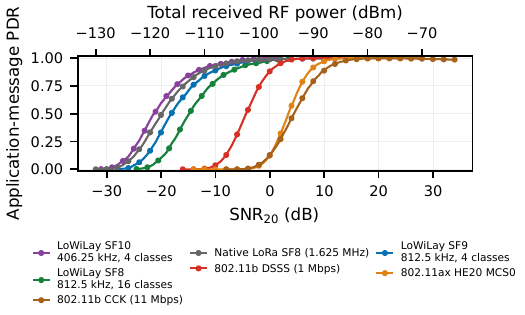}
  \caption{PDR in TGax Model~D for the same \system{} transmit profiles as in Fig.~\ref{fig:pdr}, here with multipath-adapted CNNs, and for the Wi-Fi and native LoRa references.}
  \Description{The Model D delivery curves for all three LoWiLay profiles reach the 95 percent target at lower received powers than the standard Wi-Fi curves.}
  \label{fig:pdr_tgax_d}
  \vspace{-8pt}
\end{figure}

For each of the three \system{} profiles, we start from its AWGN-trained CNN and fine-tune it on a mixture of AWGN and TGax B/D/E training data.
We compare the original AWGN model and the fine-tuned checkpoints on a separate development set with the same channel types.
For all three profiles, this procedure selects the checkpoint after the second fine-tuning epoch.
We evaluate the selected receiver with 2\,000 independent messages and channel realizations per power point at 0.5~dB spacing.
The Wi-Fi and native LoRa reference curves use their existing independent test sets of 10\,000 messages per power point.

Figure~\ref{fig:pdr_tgax_d} reports the Model-D PDR with pointwise exact binomial 95\% confidence intervals.
The first sampled powers with at least 95\% PDR are $-101$, $-104$, and $-106.5$~dBm for SF8, SF9, and SF10, respectively, compared with $-96$~dBm for 802.11b DSSS (1~Mbps).
Table~\ref{tab:tgax_thresholds} reports the sampled thresholds in all three channels.
\begin{table}[t]
  \caption{First sampled $P_r$ with $\geq$95\% PDR in TGax channels.}
  \label{tab:tgax_thresholds}
  \centering
  \small
  \begin{tabular}{@{}lrrr@{}}
    \toprule
    Profile & Model B & Model D & Model E \\
    \midrule
    \shortstack[l]{\system{} SF8\\812.5 kHz, 16 classes} & $-101.5$ & $-101$ & $-103$ \\
    \shortstack[l]{\system{} SF9\\812.5 kHz, 4 classes} & $-104.5$ & $-104$ & $-106$ \\
    \shortstack[l]{\system{} SF10\\406.25 kHz, 4 classes} & $-108.5$ & $-106.5$ & $-108$ \\
    802.11b DSSS (1 Mbps) & $-93.5$ & $-96$ & $-97.5$ \\
    \bottomrule
  \end{tabular}
\end{table}
The sampled attenuation reserves over 802.11b DSSS (1~Mbps) in B/D/E are 8/5/5.5~dB for SF8, 11/8/8.5~dB for SF9, and 15/10.5/10.5~dB for SF10.
Compared with the AWGN reserves in Section~\ref{sec:results}, the gains are smaller for all three profiles, by 2.5--3.5~dB in Model~B, 6--7~dB in Model~D, and 5.5--7~dB in Model~E.

\subsection{Carrier-frequency offset (CFO)}\label{sec:cfo}
We compare \system{} with and without CFO search and correction.
Both receiver variants process the same spectral-scan reports from each simulated reception of a \system{} packet, with the same channel, arrival time, and noise realization.
We test 19 relative CFOs from $-150$ to $+150$~kHz, including $\pm121.85$~kHz, the worst-case relative CFO at 2.437~GHz for two Wi-Fi devices with a $\pm25$~ppm transmit-frequency tolerance~\cite{ieee80211-2024}.
We apply a constant CFO before receiver filtering and keep the relative sampling-frequency offset at zero.
The SF8, SF9, and SF10 profiles all use 1.625~MHz chirps and 16 data-chirp classes.
We use AWGN-trained CNNs in AWGN and multipath-adapted CNNs in TGax D.
For each profile and channel, we test five received powers spaced by 0.5~dB around the reference power in Table~\ref{tab:cfo}, with 1\,000 independent test messages per point.

\begin{figure}[t]
  \centering
  \includegraphics[width=0.95\columnwidth]{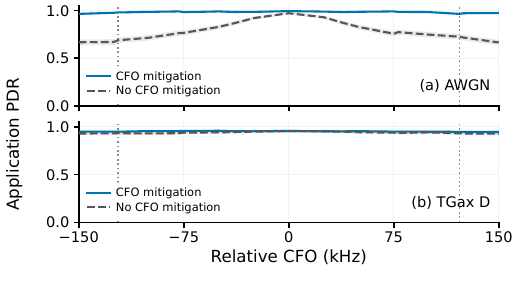}
  \vspace{-8pt}
  \caption{PDR versus CFO for \system{} SF10 (1.625~MHz, 16 classes) in AWGN ($-114.5$~dBm) and TGax D ($-104$~dBm). Shading shows pointwise 95\% confidence intervals.}
  \Description{The receiver with frequency-offset compensation maintains higher delivery at large offsets. The difference is more pronounced in AWGN than in Model D at the tested powers.}
  \label{fig:cfo}
  \vspace{-2pt}
\end{figure}

Figure~\ref{fig:cfo} shows the CFO sweep for SF10 at the reference powers.
In AWGN at $-114.5$~dBm, CFO mitigation raises PDR from 68.9\% to 98.0\% at $-121.85$~kHz and from 72.6\% to 96.5\% at $+121.85$~kHz.
At $\pm121.85$~kHz and the reference powers, the PDR gains range from 14.3 to 29.1 percentage points in AWGN and from 0.3 to 1.6 percentage points in TGax D across the three SFs.
After Holm correction across the 18 exact paired tests in Table~\ref{tab:cfo}, three TGax D gains are statistically significant at the 5\% level.
These gains range from 0.9 to 1.6 percentage points and occur for SF9 at $-121.85$~kHz and for SF10 at both $-121.85$ and $+121.85$~kHz.
Across the sampled offsets within $\pm121.85$~kHz, the minimum empirical PDR with mitigation in AWGN is 95.0\%, 97.7\%, and 96.5\% for SF8, SF9, and SF10 at their respective reference powers.

To check for false detections and false message acceptance, we test 20\,000 noise-only windows per configuration and observe neither a packet detection nor a CRC-valid message. We also observe zero CRC-valid messages in 2\,000 noise-only windows with forced acquisition.

\begin{table}[t]
  \caption{\system{} PDR (\%) with CFO search disabled $\to$ enabled. All profiles use 1.625~MHz chirps and 16 classes.}
  \label{tab:cfo}
  \centering
  \small
  \setlength{\tabcolsep}{2pt}
  \begin{tabular}{@{}lrrrrr@{}}
    \toprule
    Channel & SF & $P_r$ (dBm) & \multicolumn{3}{c}{Relative CFO (kHz)} \\
    \cmidrule(l){4-6}
    & & & $0$ & $-121.85$ & $+121.85$ \\
    \midrule
    AWGN & 8 & $-111.5$ & $95.3\!\to\!97.2$ & $80.7\!\to\!96.7$ & $80.0\!\to\!95.0$ \\
    AWGN & 9 & $-113.5$ & $98.9\!\to\!99.7$ & $83.7\!\to\!98.2$ & $83.4\!\to\!97.7$ \\
    AWGN & 10 & $-114.5$ & $97.2\!\to\!99.4$ & $68.9\!\to\!98.0$ & $72.6\!\to\!96.5$ \\
    TGax D & 8 & $-100.5$ & $95.9\!\to\!96.1$ & $95.1\!\to\!95.4$ & $94.7\!\to\!95.1$ \\
    TGax D & 9 & $-103.0$ & $95.7\!\to\!95.7$ & $94.0\!\to\!94.9$ & $93.9\!\to\!94.7$ \\
    TGax D & 10 & $-104.0$ & $95.6\!\to\!95.7$ & $93.4\!\to\!94.9$ & $93.2\!\to\!94.8$ \\
    \bottomrule
  \end{tabular}
\end{table}

\subsection{Sensitivity to Spectral-Scan Timing}\label{sec:scan_timing}
Wi-Fi spectral scanners can report FFT powers at irregular intervals, with
occasional gaps~\cite{zhou2026scanning}.
We vary report availability in AWGN for SF8 and SF10, both with 1.625~MHz chirps and 16 data-chirp classes. For each profile, we keep the FFT window, CNN, frame layout, and noise reference fixed.
We vary the regular report interval in 12.8~$\mu$s increments up to
38.4~$\mu$s for SF8 and 89.6~$\mu$s for SF10.
To test an isolated gap, we omit reports from a regular 12.8~$\mu$s stream when their FFT window is centered within the first SYNC chirp (Fig.~\ref{fig:direct_chirp_frame}).
A burst schedule labeled $N/N$ delivers $N$ consecutive reports and omits
the next $N$ on the 12.8~$\mu$s grid.
We test 4/4, 8/8, and 16/16 for both SFs and also 32/32 and 64/64 for SF10.
All burst schedules have the same mean report rate as the regular 25.6~$\mu$s schedule.
We randomize the schedule's initial slot for each capture.

\begin{figure}[t]
  \centering
  \includegraphics[width=\columnwidth]{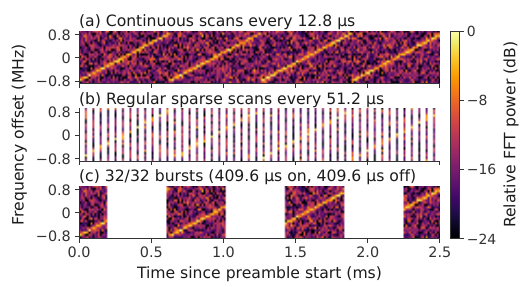}
  \caption{Spectrograms of the same simulated \system{} SF10 preamble in AWGN ($\mathrm{SNR}_{20}=-6$~dB). White bands indicate missing FFT reports
  while the transmission continues.}
  \Description{Three views of the same preamble show continuous reports, regularly spaced sparse reports, and bursts separated by intervals with omitted reports.}
  \label{fig:scan_timing_spectrogram}
  \vspace{-8pt}
\end{figure}

Figure~\ref{fig:scan_timing_spectrogram} shows how the spacing of missing
reports changes which parts of a chirp the receiver observes.
Regular scans at 51.2~$\mu$s retain one in four FFT windows, spreading short observations across each chirp.
The 32/32 schedule instead alternates 409.6~$\mu$s of consecutive reports with an equally long pause, which can leave much of a chirp unobserved.

For each trial packet start and frequency alignment, the receiver computes an acquisition score that measures how closely the observed spectral powers match the known prefix.
The original method can count a report several times when multiple evaluation times in a gap select the same report. The report-based method in Section~\ref{sec:cfo_acquisition} counts each available report whose FFT window lies completely within the trial prefix once.
We compare the two methods on the same captures, using the same threshold calibration procedure, data-chirp interpolation, and CNN.

\begin{figure*}[t]
  \centering
  \includegraphics[width=0.94\textwidth]{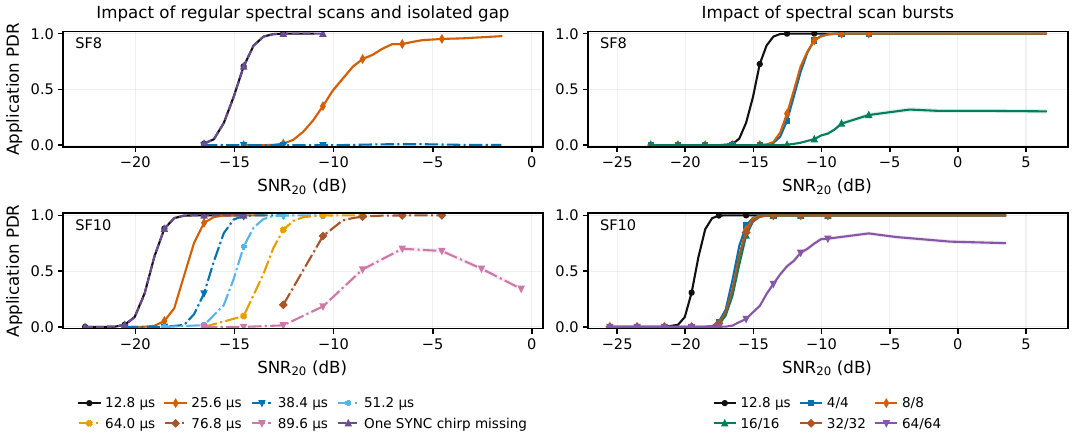}
  \vspace{-8pt}
  \caption{Application-level PDR for regular scans and an isolated SYNC gap (left) and scan bursts (right). Shading marks exact pointwise 95\% binomial confidence intervals.}
  \Description{The top row shows SF8 and the bottom row SF10. Regularly spaced missing reports and long scan pauses reduce delivery, while omitting one sync chirp has little effect in this test.}
  \label{fig:pdr_scan_timing}
  \vspace{-8pt}
\end{figure*}

Figure~\ref{fig:pdr_scan_timing} shows PDR with report-based acquisition for SF8 and SF10 (1.625~MHz, 16 classes), using 2\,048 independent four-byte messages per SNR point and 0.5~dB steps around the PDR transitions.
Omitting the first SYNC chirp's reports leaves the sampled 95\%-PDR threshold unchanged for both SFs. Doubling the regular interval from 12.8 to 25.6~$\mu$s raises that threshold by 9.0~dB for SF8 and 2.0~dB for SF10. At the same mean report rate, the 4/4 schedule lowers it by 5.5~dB for SF8 and raises it by 1.0~dB for SF10 relative to regular 25.6~$\mu$s reports.
SF8 stays below 1\% PDR at 38.4~$\mu$s throughout the tested SNR range. SF10 reaches 95\% PDR at 76.8~$\mu$s with 8.5~dB more SNR than at 12.8~$\mu$s, and peaks at 70.1\% PDR at 89.6~$\mu$s.

At fixed received power, reducing the report rate sixfold reduces the
observed signal energy per chirp by the same factor on average.
Matching the observed energy by increasing received power would require
$10\log_{10}(6) \approx 7.8$~dB, close to the measured 8.5~dB shift at
95\% PDR.
With 89.6~$\mu$s reports at the highest tested SNR, SF10 still finds
a correct start candidate in all 2\,048 captures but delivers only
699 messages.
This indicates that missing observations of the chirp trajectory also limit decoding.

With spectral-scan bursts, SF8 reaches 95\% PDR at the same sampled SNR for 4/4 and 8/8.
Its best PDR drops to 31.9\% for 16/16. SF10 reaches 95\% PDR through 32/32
and delivers all 2\,048 messages with 32/32 at the highest tested SNR.
At 64/64, the best SF10 PDR is 83.8\%.
The longest tested pauses for each SF exceed one chirp duration.
At the highest tested SNR, the receiver finds a correct start candidate in every capture for SF8 with 16/16 and SF10 with 64/64, while delivery reaches
30.3\% and 75.1\%, respectively.
On the same SF10 captures with a SYNC gap, report-based acquisition achieves 97.7\% PDR at $-18.0$~dB $\mathrm{SNR}_{20}$, compared with 47.8\% for the original acquisition method with recalibrated thresholds.

Regularly omitting reports reduces the observations available for every
data chirp.
The packet search can pool observations across the entire acquisition prefix, while the CNN classifies each data chirp separately.
At 25.6~$\mu$s, an SF8 chirp contains about six measured reports.
Interpolation fills the CNN input grid but cannot recover unobserved
changes in the spectrum.
In a separate diagnostic at $-99.5$~dBm, with the exact packet start
supplied to the decoder, SF8 delivers 121 of 128 messages at 25.6~$\mu$s
and all 128 at 12.8~$\mu$s.
The losses at this power therefore persist even with perfect timing.

\subsection{Projected outdoor coverage}
\label{sec:coverage}
To gain a better understanding of how the sensitivity gain of \system{} translates into distance and coverage, we conduct the following study.
We estimate the outdoor coverage of \system{} and 802.11b DSSS (1~Mbps) in the Munich outdoor scene of Sionna RT (ray tracing) 2.2.0~\cite{aitaoudia2025sionnart} using 169\,871 outdoor grid points at 1~m spacing.
At each point, two independently seeded ray-tracing passes provide path coefficients and delays.
We add the path powers incoherently, average the two passes in linear power, and use the resulting nominal RF power for every method.
We use the paths found in each pass to select an AWGN or TGax B/D/E PDR curve.
We select the AWGN curve when one path carries at least 90\% of the power and the response ripple across 20~MHz is at most 1~dB.
Otherwise, a point without a line-of-sight path is assigned to the eligible TGax profile with the closest nominal RMS delay spread. Eligibility requires the 99\%-power excess delay to lie within the profile's delay support and the RMS delay spread within half that support.
Both passes must support and agree on a curve for that curve to be used. For the remaining points with resolved power, we interpolate each B/D/E curve linearly in dBm and take the lowest of the three PDRs.
A spatial grid point is covered when its interpolated four-byte message PDR is at least 75\%, and it represents 1~m$^2$ in the area estimate.
Table~\ref{tab:coverage_setup} lists all parameters.

For each \system{} profile, the projection uses the TGax curves from Fig.~\ref{fig:pdr_tgax_d} and Table~\ref{tab:tgax_thresholds}, and a separate AWGN sweep with the same multipath-adapted CNN.

\begin{figure}[t]
  \centering
  \includegraphics[width=0.9\columnwidth]{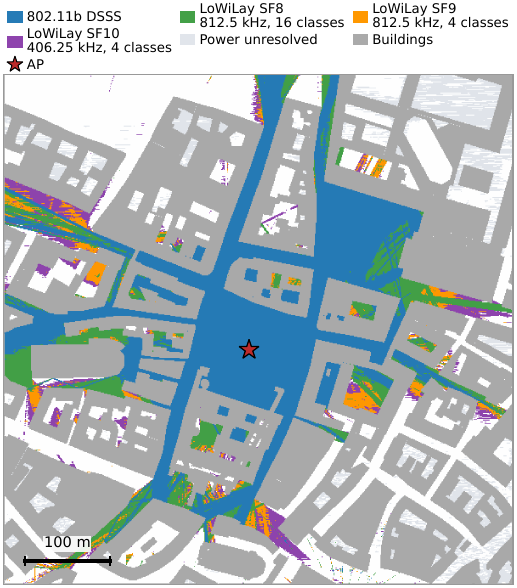}
  \caption{Projected coverage in Munich at PDR $\geq75\%$.}
  \Description{The outdoor map marks the transmitter and shows the shortest-airtime mode that meets the delivery target at each covered grid point. Additional areas around the DSSS footprint are covered by the LoWiLay profiles.}
  \label{fig:coverage}
  \vspace{-8pt}
\end{figure}

\begin{table}[t]
  \caption{Coverage-projection parameters.}
  \label{tab:coverage_setup}
  \centering
  \small
  \setlength{\tabcolsep}{3pt}
  \begin{tabular}{@{}p{0.34\columnwidth}p{\dimexpr0.66\columnwidth-2\tabcolsep\relax}@{}}
    \toprule
    Parameter & Value \\
    \midrule
    Scene / region & Munich (outdoor); $x\in[-250,350)$~m, $y\in[-200,400)$~m \\
    Carrier / transmit power & 2.437~GHz / 20~dBm \\
    Antenna gains & 0~dBi at both endpoints \\
    Transmitter position / receiver height & $(39,76,8)$~m / 1.5~m \\
    Grid / outdoor points & 1~m / 169\,871 \\
    Noise reference & 290~K, noise figure 3~dB; $N_{20}\approx-98$~dBm \\
    Path depth / passes & 9 / 2 \\
    Rays per source per call & $12.8\times10^6$; $64\times10^6$ for the first 60\,528 points of pass 1 \\
    Propagation & Line of sight, specular/diffuse reflection, wedge/edge diffraction, refraction \\
    Methods & \system{} profiles in Table~\ref{tab:tgax_thresholds}, 802.11b DSSS (1~Mbps) \\
    Coverage criterion & PDR $\geq75\%$, four application bytes \\
    Material properties & Frequency-dependent permittivity \& conductivity from International Telecommunication Union models \\
    \midrule
    Material & Eff. thickness [m], scattering amplitude $S$ \\
    Marble / brick & $(1.5,0.2)$ / $(0.5,0.3)$ \\
    Concrete / wood & $(0.5,0.2)$ / $(0.3,0.2)$ \\
    Metal & $(0.005,0.05)$ \\
    \bottomrule
  \end{tabular}
\end{table}

Figure~\ref{fig:coverage} colors each covered point by the mode with the shortest RF airtime that meets the PDR target. In increasing order of airtime, the modes are 802.11b DSSS (1~Mbps), \system{} SF8 (812.5~kHz, 16 classes), SF9 (812.5~kHz, four classes), and SF10 (406.25~kHz, four classes).
White denotes PDR below the target, pale gray denotes points where neither pass found a path, gray denotes buildings, and the star marks the transmitter.
The estimated areas are 56\,988~m$^2$ for DSSS and 72\,463, 78\,158, and 85\,287~m$^2$ for \system{} SF8, SF9, and SF10.
The estimated coverage areas for these three \system{} profiles are 27.2\%, 37.1\%, and 49.7\% larger than for DSSS, respectively.
This suggests that the reception reserve can extend the low-rate fallback into marginal Wi-Fi locations at the cost of increased airtime.


\section{Discussion}\label{sec:discussion_and_future_work}

Prototype and over-the-air validation remain future work.
A prototype needs control of the CCK payload bits at the transmitter and access to spectral-scan reports at the receiver. 
The Linux \texttt{ath10k} driver exposes 256-bin reports on supported Atheros chipsets~\cite{linuxath10kspectral}.
The prototype should test whether the transmitter can reproduce the back-to-back timing of the Wi-Fi frame train assumed in the simulations when it accesses a shared channel~\cite{roesler2026wiloplusplus}.
Section~\ref{sec:scan_timing} quantifies the effect of synthetic scan schedules on acquisition and message recovery. 
Hardware tests should measure scan intervals and gaps during reception and characterize missing spectral bins, report-time jitter, clock offsets, quantization, and AGC effects. 
Over-the-air tests should also measure device-specific sensitivity, communication range, propagation through obstacles, and sustained application goodput.

The waveform simulations cover AWGN and static multipath using the non-line-of-sight settings of TGax models B, D, and E. 
However, time-varying propagation and interference require further evaluation.
The reported reception thresholds in Tables~\ref{tab:thresholds} and~\ref{tab:tgax_thresholds} are the lowest sampled received powers that achieve at least 95\% empirical PDR. 
They depend on the finite test sets and the 0.5~dB power grid.
The outdoor coverage estimate in Section~\ref{sec:coverage} uses ray tracing to choose among simulated PDR curves. Each TGax curve summarizes reception across an ensemble of realizations of one channel model.
Over-the-air measurements with real devices in representative outdoor environments would help establish how well the projection estimates coverage.

The reported application goodput for the one-way, four-byte link is normalized by RF airtime. 
It excludes channel-access delay, feedback, retransmissions, and software processing time.
Future studies should evaluate other payload sizes and bidirectional operation, including the cost and reliability of the feedback path. 
Coexistence tests should assess whether native 2.4~GHz LoRa receivers detect or falsely accept the emulated signals and quantify interference to other transmissions.
\section{Conclusion}\label{sec:conclusion}
\system{} provides a low-rate software PHY fallback for IoT links by combining CCK-based waveform emulation and spectral-scan decoding on Wi-Fi radios at both endpoints.
Waveform-level simulations of four-byte messages include emulation distortions and full Wi-Fi frame overhead. 
With gap-free spectral scanning, the three selected profiles tolerate 11--17.5~dB more attenuation in AWGN and 5--15~dB more in static TGax B/D/E channels than 802.11b DSSS (1~Mbps) at 95\% empirical PDR.
They use 13.44--182.24~ms of RF airtime per message, compared with 0.48~ms for DSSS. 
The configuration sweep reaches an 18.5~dB advantage with SF10, 406.25~kHz, and two chirp classes, at 333.5~ms of RF airtime per message.
In separate AWGN tests with the SF10 reference profile, CFO correction raises PDR from 68.9\% to 98.0\% at $-121.85$~kHz CFO and $-114.5$~dBm received power.
With spectral-scan reports every 76.8~$\mu$s, this profile reaches 95\% PDR at a sampled SNR 8.5~dB higher than with 12.8~$\mu$s reports.
The Munich ray-tracing projection estimates 27.2--49.7\% more covered area than DSSS at a 75\% PDR target. 
%

\bibliographystyle{ACM-Reference-Format}
\bibliography{references}
\end{document}